\RequirePackage{iftex}
\ifpdf
  \RequirePackage{graphicx}
  \expandafter\def\csname opt@graphicx.sty\endcsname{dvipdfmx}
\fi
\documentclass{jps-cp}
\usepackage{mathptmx}   % Times, as in the Word template; remove to use the class default font
\usepackage{textcomp}
\makeatletter
\newcommand\plaintabular{\def\tabular{\let\@halignto\@empty\@tabular}}
\newcommand\astable{\def\@captype{table}}   % makes the next \caption a Table caption
\makeatother

\newcommand{\kHg}[1]{$\kappa$-(ET)$_{4}$Hg$_{3-\delta}$#1$_{8}$}
\newcommand{\kHgX}{$\kappa$-(ET)$_{4}$Hg$_{3-\delta}$\textit{X}$_{8}$}
\newcommand{\wn}{\,cm$^{-1}$}
\newcommand{\nuu}[1]{$\nu_{#1}$}
\newcommand{\xR}{$x^{\mathrm{eff}}_{\mathrm{Raman}}$}
\newcommand{\ETCu}{(ET)Cu[N(CN)$_{2}$]$_{2}$}
\newcommand{\kCuBr}{$\kappa$-(ET)$_{2}$Cu[N(CN)$_{2}$]Br}
\newcommand{\bICl}{$\beta'$-(ET)$_{2}$ICl$_{2}$}
\newcommand{\Ptwo}{$P2_{1}/c$}
\newcommand{\Ctwo}{$C2/c$}

\title{Crystal Structure and Molecular Charge of Two Crystal Morphologies of \kHgX\ (\textit{X} = Cl, Br)}

\author{Dita Puspita \textsc{Sari}$^{1,2,3*}$,
Arifa D. \textsc{Agustin}$^{2}$, Aulia A. \textsc{Firdaus}$^{2}$, Tsukasa \textsc{Takahashi}$^{2}$,
Ishana \textsc{Tupe}$^{1}$, Fathan M. \textsc{Santana}$^{2}$, Muhammad K. \textsc{Nuryadin}$^{4}$,
Yasuyuki \textsc{Ishii}$^{2}$, Isao~\textsc{Watanabe}$^{3,5}$, Izabela I. \textsc{Rzeznicka}$^{1,2}$,
and Hiromi \textsc{Taniguchi}$^{6}$}

\inst{$^{1}$Innovative Global Program, Shibaura Institute of Technology, Tokyo 135-8548, Japan\\
$^{2}$Graduate School of Engineering and Science, Shibaura Institute of Technology, Tokyo 135-8548, Japan\\
$^{3}$Nuclear Structure Research Group, RIKEN Nishina Center, Wako 351-0198, Japan\\
$^{4}$Comprehensive Research Organization for Science and Society, Ibaraki 319-1106, Japan\\
$^{5}$Graduate School of Science, Hokkaido University, Sapporo 060-0810, Japan\\
$^{6}$Graduate School of Science and Engineering, Saitama University, Saitama 338-8570, Japan}

\email{dita@shibaura-it.ac.jp}

\recdate{September 24, 2026}

\abst{The self-doped organic superconductor $\kappa$-(ET)$_{4}$Hg$_{3-\delta}$Br$_{8}$, where ET denotes
bis(ethylene\-dithio)\-tetra\-thia\-fulvalene, and its sister compound $\kappa$-(ET)$_{4}$Hg$_{3-\delta}$Cl$_{8}$ each grow in two reproducible crystal morphologies, a nearly isotropic
Type A and an elongated Type B. We compared the crystal structures and molecular charge of all four crystal types by
single-crystal X-ray diffraction and Raman spectroscopy. Within each compound, Type A and Type B have nearly identical
unit-cell volumes and interlayer repeats, although the Type A bromide refines in a lower-symmetry,
pseudo-orthogonal cell suggestive of twinning. The charge-sensitive Raman mode indicates a smaller molecular charge, and
thus a higher effective Hg content, in Type A than in Type B for the bromide; the chloride shows the same tendency, but
its difference is within the fitting uncertainty, consistent with elemental analysis. We discuss two scenarios for the
weaker superconducting shielding of Type A: a different Hg concentration and hence band filling, and twinning that
disrupts superconducting connectivity.}

\kword{organic superconductor, $\kappa$-(ET)$_{4}$Hg$_{3-\delta}$\textit{X}$_{8}$, ET, self-doping, single-crystal
X-ray diffraction, Raman spectroscopy, crystal morphology, twinning}

\begin{document}
\maketitle

%% ====================================================================
\section{Introduction}
The layered organic conductor \kHg{Br} ($\kappa$-HgBr), where ET denotes bis(ethylene\-dithio)\-tetra\-thia\-fulvalene, is an
ambient-pressure superconductor with $T_{\mathrm{c}} \approx 4.3$~K~\cite{Lyubovskaya1987}. Its ET layers form a
$\kappa$-type dimer arrangement on a nearly isotropic triangular lattice~\cite{Sari2023SSP}, alternating with Hg--Br layers whose Hg
sublattice is incommensurate with the ET lattice~\cite{Lyubovskaya1987}. The Hg deficiency $\delta \approx 0.11$
hole-dopes the half-filled dimer band~\cite{Oike2015,Oike2017,Oike2024}. The isostructural \kHg{Cl} ($\kappa$-HgCl) has a
larger Hg deficiency~\cite{Lyubovskii1996}, and its spin susceptibility deviates from the triangular towards the
square-lattice model~\cite{Sari2023SSP}.

Because the band filling is set by the Hg content $x = 3 - \delta$, its variation between crystals matters. $\kappa$-HgBr
grows in two reproducible morphologies with strongly different superconducting shielding~\cite{Sari2023JPCS,Tupe2026},
and the same morphologies occur in $\kappa$-HgCl. Here we compare the structures of all four crystal types by
single-crystal X-ray diffraction (SCXRD) and determine their ET molecular charge, and hence $x$, by Raman spectroscopy.

%% ====================================================================

\section{Experimental}
Single crystals of $\kappa$-HgBr and $\kappa$-HgCl were grown electrochemically at Saitama University and Shibaura
Institute of Technology. They were sorted by the in-plane aspect ratio length/width, $L/W$, of the crystal plate into
Type A ($L/W \approx 1$) and Type B ($L/W > 1$)~\cite{Tupe2026}. Typical $\kappa$-HgBr crystals measure
$\approx 1.8 \times 1.8 \times 0.28$~mm$^{3}$ (Type A) and $\approx 1.8 \times 1.3 \times 0.26$~mm$^{3}$
(Type B)~\cite{Tupe2026}. SCXRD data were collected with a Bruker D8 Quest diffractometer at $T = 302(2)$~K using
Mo~K$\alpha$ radiation, and the structures were refined with SHELXL as average structures, without modelling the
incommensurate modulation. Raman spectra were recorded at room temperature with a HORIBA LabRAM HR Evolution spectrometer
(vertically polarized 632.8~nm He--Ne laser, $\times$10 objective with NA = 0.25, 600 grooves~mm$^{-1}$ grating, 100~\textmu m confocal hole)
in backscattering from the $bc$ plane, without polarization analysis of the scattered light. Neutral density filters
prevented radiation damage. Spectra were accumulated for
60~s and averaged over at least three locations on each crystal. The diffraction-limited spot diameter is
$\approx 3.1$~\textmu m, and the spectral resolution, determined from the laser line, is 2.6\wn. The wavenumber scale was
calibrated on each measurement day against the Si phonon at 520.7\wn. \kCuBr\ was measured on
a separate day with a 200~\textmu m hole. Raman, SEM-EDX, and EPMA used the same crystals for $\kappa$-HgBr and crystals of the
same batch for $\kappa$-HgCl; SCXRD used separate uncut crystals without visible twinning, assumed to be representative.

%% ====================================================================
\section{Results and Discussion}

%% Fig. 1 and Table I share one float so that they always stay together on the same page.
\begin{figure}[t]
  \centering
  \includegraphics[width=1\linewidth]{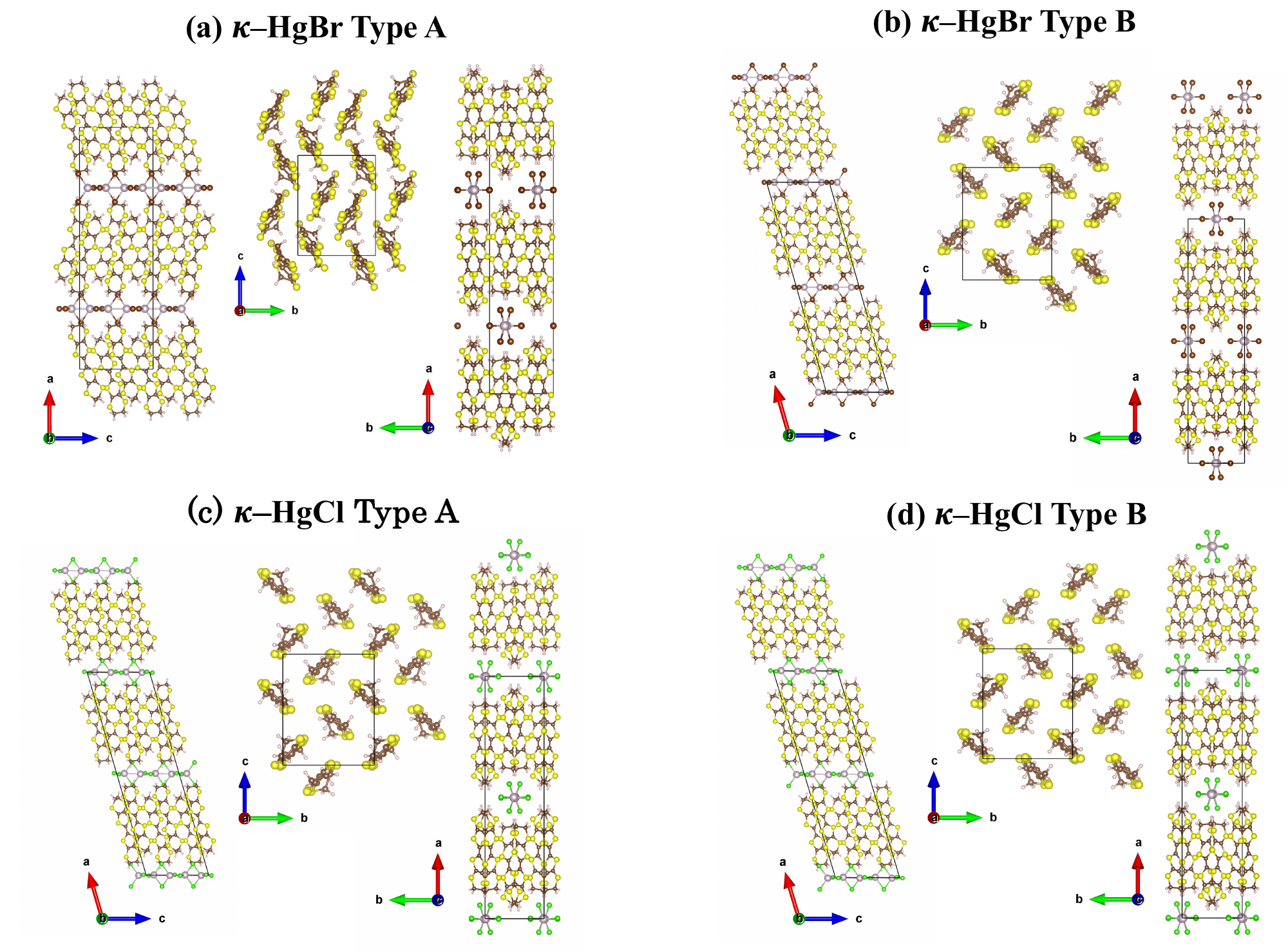}
  \caption{(Color online) Crystal structures of (a) $\kappa$-HgBr Type A, (b) $\kappa$-HgBr Type B, (c) $\kappa$-HgCl
  Type A, and (d) $\kappa$-HgCl Type B determined by SCXRD. For each crystal type, the left panel shows the view along
  $b$ (layer stacking along $a$), the middle panel the ET layer in the $bc$ plane, and the right panel the view along $c$. Yellow: S; brown: C; grey: Hg; dark red: Br; green: Cl.}
  \label{fig:structure}

  \vspace{8pt}
  \astable
  \caption{Lattice parameters of the four crystal types obtained by SCXRD at $T = 302(2)$~K, together with the
  interlayer repeat $a\sin\beta$ and the in-plane area $bc$ of the ET layer. $R_{1}$ is given for $I > 2\sigma(I)$;
  $R_{\mathrm{int}}$ is the merging residual.}
  \label{tab:lattice}
  \centering
  \plaintabular\footnotesize
  \setlength{\tabcolsep}{3pt}
  \vspace{0.5em}
  \resizebox{\textwidth}{!}{%
  \begin{tabular}{lcccccccccc}
    \hline\hline
    Sample & Space group & $a$ (\AA) & $b$ (\AA) & $c$ (\AA) & $\beta$ (\textdegree) & $V$ (\AA$^{3}$) &
      $a\sin\beta$ (\AA) & $bc$ (\AA$^{2}$) & $R_{1}$ & $R_{\mathrm{int}}$ \\
    \hline
    $\kappa$-HgBr A & \Ptwo & 36.996 & 8.714 & 11.234 & 90.04 & 3621.65 & 36.996 & 97.89 & 0.226 & 0.125 \\
    $\kappa$-HgBr B & \Ctwo & 38.588(3) & 8.6945(7) & 11.2346(11) & 106.119(3) & 3621.1(5) & 37.071 & 97.68 & 0.170 & 0.078 \\
    $\kappa$-HgCl A & \Ctwo & 37.536(5) & 8.7755(13) & 11.1136(15) & 106.261(4) & 3514.3(9) & 36.034 & 97.53 & 0.205 & 0.095 \\
    $\kappa$-HgCl B & \Ctwo & 37.530(6) & 8.7475(16) & 11.164(2) & 106.740(7) & 3509.8(11) & 35.940 & 97.66 & 0.266 & 0.052 \\
    \hline\hline
  \end{tabular}}
\end{figure}

\subsection{Crystal structures of the four crystal types}
Figure~\ref{fig:structure} shows the refined structures, and Table~\ref{tab:lattice} lists the lattice parameters. In all
four crystal types, ET layers parallel to the $bc$ plane alternate with Hg--\textit{X} anion layers along $a$, and there
are $Z = 2$ formula units per cell. The Type B bromide and both chloride types refine in \Ctwo, in agreement with the
structure reported for $\kappa$-HgBr~\cite{Lyubovskaya1987,Li1998}.

\textit{Halide dependence.} Replacing Br with Cl reduces the unit-cell volume by $\approx 3.0$\%, primarily through a
decrease in the repeat distance perpendicular to the conducting ET layers, $a\sin\beta$ ($\approx 2.8$\%). In contrast,
the in-plane area $bc$ changes by less than 0.4\%.

\textit{Morphology dependence.} Within each halide, Type A and Type B have nearly identical unit-cell volumes, interlayer
repeats $a\sin\beta$, in-plane areas $bc$ and ET packing. Both $\kappa$-HgCl types refine in \Ctwo~\cite{Sari2024};
their volumes differ by 4.5~\AA$^{3}$ (0.13\%), with the largest differences in $b$ (0.3\%), $c$ (0.5\%) and $\beta$
(0.48\textdegree). For $\kappa$-HgBr Type A, fast scans of five crystals all indicated a primitive monoclinic
cell, and the best crystal refines in \Ptwo\ with $\beta \approx 90^{\circ}$ (pseudo-orthorhombic), whereas Type B refines in \Ctwo\ ($\beta = 106.119(3)^{\circ}$)~\cite{Li1998,Sari2024};
nevertheless, their volumes and $a\sin\beta$ agree within 0.2\%. The Type A data contain strong reflections that violate
the $C$-centring of the Type B lattice (mean intensity $\approx 40$\% of that of the allowed reflections), while the
$2_{1}$ and $c$-glide conditions of \Ptwo\ are obeyed, so the lower symmetry is not a setting artefact.

%% --------------------------------------------------------------------
\subsection{Estimation of the effective Hg concentration from Raman spectroscopy}
\textit{Charge-count relation.} Assuming fully ionized Hg$^{2+}$ and \textit{X}$^{-}$, the average positive charge
$\rho$ per ET molecule in (ET)$_{4}$Hg$_{x}$\textit{X}$_{8}$ is fixed by charge neutrality,
\begin{equation}
  4\rho + 2x - 8 = 0, \quad \text{i.e.} \quad x = 4 - 2\rho .
  \label{eq:neutral}
\end{equation}
The stoichiometric composition $x = 3$ gives $\rho = +0.5$, one hole per (ET)$_{2}$ dimer, i.e.\ a half-filled dimer
band. A Hg deficiency $\delta$ gives $\rho = 0.5 + \delta/2$, so the nominal $\delta = 0.11$ corresponds to
$\rho = 0.555$, or 1.11 holes per dimer. A preliminary X-ray photoelectron spectroscopy test on
non-fresh crystals of all four types shows one dominant Hg 4f doublet without a systematic Type A/Type B difference,
consistent with one dominant Hg environment; a systematic study is ongoing.

\begin{figure}[tb]
  \centering
  \includegraphics[width=0.9\linewidth]{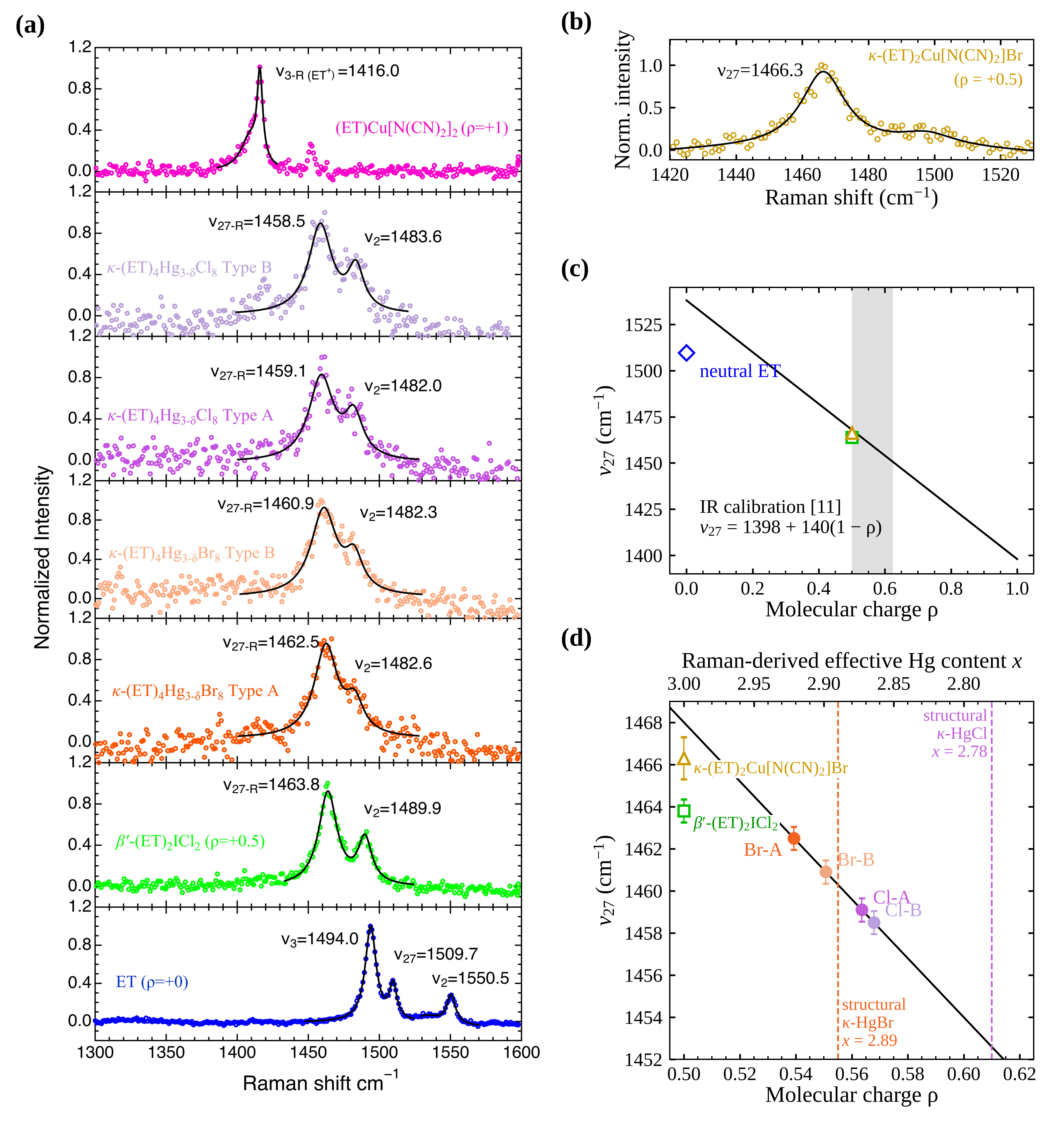}
  \caption{(Color online) (a) Raman spectra of the four $\kappa$ crystal types and the references \ETCu\ ($\rho = +1$),
  \bICl\ ($\rho = +0.5$) and neutral ET ($\rho = 0$). (b) \kCuBr\ ($\rho = +0.5$),
  measured with a 200~\textmu m hole. Lines: Lorentzian fits; frequencies Si-calibrated. (c) Infrared \nuu{27} calibration
  [Eq.~(\ref{eq:cal}), Ref.~\cite{Yamamoto2005}] with the $\rho = +0.5$ references and neutral ET (boat, not used).
  (d) Enlarged view with the $\kappa$ crystals (error bars $\pm 0.55$\wn); top axis $x = 4 - 2\rho$; dashed lines:
  structural $x$ of $\kappa$-HgBr (2.89) and $\kappa$-HgCl (2.78)~\cite{Lyubovskaya1987,Lyubovskii1996}.}
  \label{fig:raman}
\end{figure}

\textit{Assignment.} Of the C=C stretching modes, the a$_{g}$ modes \nuu{2} and \nuu{3} couple strongly to the conduction
electrons through electron--molecular-vibration coupling, whereas the b$_{1u}$ mode \nuu{27} is hardly affected and is
therefore the standard charge probe~\cite{Yamamoto2005}. In a $\kappa$-type dimer, the \nuu{27} vibrations of the two
inversion-related molecules form an in-phase (A$_{u}$, infrared-active) and an out-of-phase (A$_{g}$, Raman-active)
combination. Girlando~\cite{Girlando2024} showed that the out-of-phase combination is strong and almost completely masks
the in-phase \nuu{3} in unpolarized spectra taken in backscattering from the conducting plane. Following
Ref.~\cite{Girlando2024}, we tentatively assign the stronger, lower band in Fig.~\ref{fig:raman}(a) to this
\nuu{27}-derived mode and the weaker band to \nuu{2}.

Because the scattered light was not analysed, a weak \nuu{3} contribution, expected $\approx 10$\wn\
higher~\cite{Girlando2024}, cannot be excluded; it would bias the fitted \nuu{27}, and hence $x$, upward. Two-Lorentzian fits give $\nu_{27} = 1462.5$, 1460.9,
1459.1, and 1458.5\wn\ for Br-A, Br-B, Cl-A, and Cl-B (mean fit standard error $\pm 0.55$\wn).

\textit{Calibration.} Girlando~\cite{Girlando2024} provides the assignment, and Yamamoto \textit{et al.}~\cite{Yamamoto2005}
provide the charge calibration of the infrared-active \nuu{27},
\begin{equation}
  \nu_{27}(\rho) = 1398 + 140\,(1 - \rho),
  \label{eq:cal}
\end{equation}
in cm$^{-1}$. Girlando used the same frequency at $\rho = 0.5$ (1468\wn) and the same slope in his simulation of the
Raman-active dimer modes~\cite{Girlando2024}; since both components derive from the same molecular mode, a similar
charge dependence is expected. The intercept refers to a calculated planar neutral molecule
(1538\wn)~\cite{Yamamoto2005}. Our neutral ET crystal, whose molecules are boat-shaped, lies 28\wn\ lower (1509.7\wn) and
therefore cannot test it. Two $\rho = +0.5$ references test the transfer of Eq.~(\ref{eq:cal}) to the Raman-active mode
[Fig.~\ref{fig:raman}(c)]: \kCuBr, which has the same $\kappa$-type dimer motif, lies 1.7\wn\ below the line, and \bICl\
(1463.8\wn) lies 4.2\wn\ below it. The infrared \nuu{27} of $\kappa$-HgBr itself, $\approx 1454$\wn~\cite{Yamamoto2005},
corresponds to $\rho \approx 0.6$ and therefore cannot serve as an infrared--Raman reference. Because the slope and linearity are not tested, we apply Eq.~(\ref{eq:cal}) only for
$\rho \approx 0.53$--0.57. Combining Eqs.~(\ref{eq:neutral}) and (\ref{eq:cal}) gives
\begin{equation}
  x_{\mathrm{Raman}} = 4 - \frac{2\,(1538 - \nu_{27})}{140},
  \label{eq:xraman}
\end{equation}
so that $\Delta x \approx 0.014\,\Delta\nu_{27}/\mathrm{cm}^{-1}$. For example, Br-A (1462.5\wn) gives
$\rho = (1538 - 1462.5)/140 = 0.54$ and $x = 2.92$ [Fig.~\ref{fig:raman}(d)].

\textit{Uncertainties.} The Type A $-$ Type B differences are 1.6\wn\ (Br) and 0.6\wn\ (Cl), i.e.\ $\Delta x = 0.023$ and
0.009. With independent errors of $\pm 0.55$\wn, a difference carries $\pm 0.78$\wn: the bromide difference is about twice
its uncertainty, whereas the chloride difference is not resolved. These relative differences do not depend on the
calibration, but the absolute \xR\ does. The $\rho = +0.5$ references lie 1.7--4.2\wn\ below Eq.~(\ref{eq:cal})
(0.02--0.06 in $x$), and nominally $\rho = +0.5$ salts scatter by $\approx 20$\wn\ in \nuu{27}
($\pm 0.045\,e$)~\cite{Priya2026a}. Eq.~(\ref{eq:cal}) reproduces the structural $x$ of $\kappa$-HgBr
(2.89~\cite{Lyubovskaya1987}; $2.90 \pm 0.02$~\cite{Priya2026b}) but exceeds that of $\kappa$-HgCl
(2.78~\cite{Lyubovskii1996}; $2.82 \pm 0.02$~\cite{Priya2026b}) by 0.04--0.09, possibly because of the smaller chloride
cell. We therefore estimate the absolute uncertainty of \xR\ as $\pm 0.1$.

\begin{table}[tb]
  \caption{Hg concentration of the four crystal types determined by SEM-EDX ($x_{\mathrm{EDX}}$) and EPMA
  ($x^{(S)}_{\mathrm{EPMA}}$)~\cite{Tupe2026}, and provisional effective Hg concentration \xR\ from
  Eq.~(\ref{eq:xraman}) (absolute uncertainty $\approx \pm 0.1$).}
  \label{tab:hg}
  \centering
  \small
  \begin{tabular}{lccc}
    \hline\hline
    Sample & $x_{\mathrm{EDX}}$ & $x^{(S)}_{\mathrm{EPMA}}$ & \xR \\
    \hline
    $\kappa$-HgBr Type A & $2.77 \pm 0.06$ & --- & 2.92 \\
    $\kappa$-HgBr Type B & $2.57 \pm 0.04$ & --- & 2.90 \\
    $\kappa$-HgCl Type A & --- & $\approx 2.75$ & 2.87 \\
    $\kappa$-HgCl Type B & --- & $\approx 2.45$ & 2.86 \\
    \hline\hline
  \end{tabular}\\[3pt]
  \parbox{0.62\linewidth}{\footnotesize $x_{\mathrm{EDX}} = 8(\mathrm{Hg/Br})$; $x^{(S)}_{\mathrm{EPMA}} = 32(\mathrm{Hg/S})$,
  normalized to the 32 S atoms of four ET molecules.}
\end{table}

The Raman values exceed the elemental ones by 0.1--0.4, most strongly for Type B. Contributions may come from the
standardless elemental quantification, the different probed volumes, and the calibration, so \xR\ is an effective,
charge-based estimate rather than a Hg occupancy.

%% --------------------------------------------------------------------
\subsection{Origin of the Type A/Type B distinction: two scenarios}
Type A and Type B are labels of crystal habit, so we compare them only within each halide (Type A is \Ptwo\ for
$\kappa$-HgBr but \Ctwo\ for $\kappa$-HgCl). The Raman-derived charge follows
$\rho_{\mathrm{Br\text{-}A}} < \rho_{\mathrm{Br\text{-}B}} < \rho_{\mathrm{Cl\text{-}A}} \approx \rho_{\mathrm{Cl\text{-}B}}$:
for the bromide, $x_{\mathrm{A}} > x_{\mathrm{B}}$, consistent with elemental analysis~\cite{Tupe2026}, whereas for the
chloride the difference is within the fitting uncertainty. Together with Sect.~3.1, this points to two scenarios for the
weaker shielding of Type A~\cite{Tupe2026}.

\textit{Scenario I: different Hg concentration.} SEM-EDX ($\kappa$-HgBr) and EPMA ($\kappa$-HgCl) both give
$x_{\mathrm{A}} > x_{\mathrm{B}}$~\cite{Tupe2026}, and the Raman \nuu{27} frequency gives the same ordering, clearly for
the bromide and as a tendency for the chloride. Through Eq.~(\ref{eq:neutral}), a larger $x$ means a smaller hole density,
$\rho - 0.5 = \delta/2$, so Type A lies closer to half filling and hence closer to the Mott-insulating state of the parent
$\kappa$-type salts. Since superconductivity in $\kappa$-HgBr depends sensitively on band
filling~\cite{Oike2015,Oike2017,Oike2024}, the lower inferred hole density of Type A may contribute to its reduced
superconducting onset and shielding~\cite{Tupe2026}. In Ref.~\cite{Tupe2026}, Type B $\kappa$-HgBr shows an onset at
4.3~K and $\sim$80\% shielding at 2~K, Type A an onset near 3~K and $\sim$30\%. Whether the small Raman difference,
$\Delta x_{\mathrm{A-B}} \approx 0.02$ ($\Delta\rho \approx 0.01$), suffices to account for this cannot be established
from the present data, so Scenario I remains a hypothesis. Moreover, the Raman $\Delta x_{\mathrm{A-B}}$ is an order of
magnitude smaller than the elemental one (0.2--0.3).

\textit{Scenario II: twinning and domain structure.} The pseudo-orthogonal Type A bromide cell (\Ptwo,
$\beta \approx 90^{\circ}$) matches Type B (\Ctwo) in volume and interlayer repeat within 0.2\%. All $R_{1}$ values are
high (0.17--0.27) because the incommensurate Hg sublattice is refined as an average structure, so $R_{1}$ is no evidence
of twinning. The indications are instead the nearly orthogonal metric, which favours twinning by pseudo-merohedry, and the
highest merging residual ($R_{\mathrm{int}} = 0.125$ vs 0.052--0.095); twinning and coexisting monoclinic and orthorhombic
domains were reported for $\kappa$-HgBr~\cite{Li1998}. A twin refinement in \Ctwo\ is required. Twin boundaries could
reduce connectivity and shielding without changing the local $T_{\mathrm{c}}$ but cannot explain the composition
difference also seen in $\kappa$-HgCl, whose Type A shows no clear twinning. Both mechanisms may coexist.

%% ====================================================================
\section{Conclusion}
Within each halide, Type A and Type B have nearly identical unit-cell volumes and interlayer repeats and the same ET
packing, but Type A $\kappa$-HgBr refines in a lower-symmetry \Ptwo\ cell and shows possible twinning. Raman spectroscopy
suggests $x_{\mathrm{A}} > x_{\mathrm{B}}$ for the bromide, consistent with elemental analysis, with the same tendency for
the chloride within uncertainty; these Raman values are provisional, as they rely on an infrared calibration. Differences
in band filling and superconducting connectivity may both contribute to the morphology-dependent superconducting response.

\section*{Acknowledgment}
We thank H. Iwasawa of National Institutes for Quantum Science and Technology (QST) for support with the X-ray photoelectron spectroscopy measurements. This work was supported by JSPS KAKENHI Grant Nos. 21K13885, 24K06133, 23H04529, and 25H01559, the JSPS Asia-Africa
Core-to-Core Program No. JPJSCCB20240005, and JST NEXUS Y-tec Nos. Y2024L0906032 and Y2025L1015059.

\end{document}